\documentclass[manuscript=article]{achemso}

\usepackage[version=3]{mhchem}
\usepackage{graphicx}
\usepackage{amsmath}
\usepackage{amssymb}
\usepackage{hyperref}
\usepackage{xcolor}

\author{M Reza Marzban}
\altaffiliation{These authors contributed equally to this work.}
\affiliation{School of Electrical and Computer Engineering, Georgia Institute of Technology, Atlanta, GA, USA}
\author{Hamed Abiri}
\altaffiliation{These authors contributed equally to this work.}
\affiliation{School of Electrical and Computer Engineering, Georgia Institute of Technology, Atlanta, GA, USA}

\author{Ashkan Zandi}
\affiliation{School of Electrical and Computer Engineering, Georgia Institute of Technology, Atlanta, GA, USA}

\author{Devin K. Brown}
\affiliation{Institute for Matter and Systems, Georgia Institute of Technology, Atlanta, GA 30332, USA}

\author{Saeed Javadizadeh}
\affiliation{School of Electrical and Computer Engineering, Georgia Institute of Technology, Atlanta, GA, USA}

\author{Ali Adibi}
\email{ali.adibi@ece.gatech.edu}
\affiliation{School of Electrical and Computer Engineering, Georgia Institute of Technology, Atlanta, GA, USA}                                                                      

\title[Switchable Transmissive VO$_2$ Display in the Visible Spectrum]
  {Electrically Switchable Transmissive VO$_2$ Display in the Visible Spectrum}

\begin{document}
\begin{abstract}
Dynamic metasurface displays that operate in transmission at visible wavelengths remain difficult to realize because tunable materials offer limited optical contrast at short wavelengths. Phase-change materials are promising, but optical loss and the difficulty of electrical actuation in transmission have slowed progress. Here we demonstrate an electrically switchable transmissive display based on a Huygens metasurface of silicon--vanadium dioxide (Si--VO$_2$) nanopillars on an indium tin oxide heater, operating at 720~nm. Two classes of meta-atoms with different aspect ratios encode a fixed pattern: one switches strongly between the semiconducting and metallic phases of VO$_2$, whereas the other transmits identically in both. The display is dark in the semiconducting ground state and transmits the pattern under a 7.4~V direct-current bias, with a measured on/off contrast of 11~dB. Because the transition occurs near 68$\,^{\circ}$C, the display is normally off, needs no write or erase pulses, and uses a single heater, providing a platform for flat switchable displays at visible wavelengths.
\end{abstract}

\section{Introduction}

Optical metasurfaces, two-dimensional arrays of subwavelength resonators, have emerged as a versatile platform for controlling the amplitude, phase, and polarization of light at subwavelength spatial resolution.\cite{yu2011light,yu2014flat,kuznetsov2024roadmap} By engineering the geometry, orientation, and material composition of individual meta-atoms, static metasurfaces have enabled a broad range of functionalities, including imaging,\cite{khorasaninejad2016metalenses,li2022inverse} holography,\cite{li2022inverse,meng2025ultranarrow} structural-color generation,\cite{hemmatyar2020fano,wang2023structural} and augmented- and virtual-reality optics.\cite{marzban2025hilab,malek2022multifunctional} However, the response of a passive metasurface is fixed once fabricated, which fundamentally limits its use in applications that demand real-time tunability,\cite{hail2025ultrafast} such as spatial light modulators,\cite{sisler2026optically,park2021all,popescu20252d} adaptive optics,\cite{abdollahramezani2022electrically,abdollahramezani2020tunable} and reconfigurable displays.\cite{hemmatyar2021enhanced,shaltout2019spatiotemporal} Reconfigurable metasurfaces overcome this constraint by incorporating active materials whose optical properties can be modulated by an external stimulus.\cite{sisler2026optically,abdollahramezani2022electrically,hemmatyar2021enhanced,kim2026overcoming,thureja2025spalled} Among the active material platforms explored to date, phase-change materials (PCMs) are especially attractive owing to the large refractive-index contrast between their distinct structural and/or electronic phases.\cite{abdollahramezani2020tunable,taghinejad2021ito}

PCMs fall into two broad classes, non-volatile and volatile.\cite{abdollahramezani2022electrically,wuttig2007phase} Non-volatile PCMs, such as the chalcogenides germanium antimony telluride (Ge$_2$Sb$_2$Te$_5$, GST) and antimony sulfide (Sb$_2$S$_3$), undergo a reversible structural transition between amorphous and crystalline states that persists after the stimulus is removed.\cite{chen2022electrically,fang2023arbitrary,lee2026incorporating,jin2023compact} Non-volatile PCMs are attractive for optical storage and for reconfigurable metasurfaces in which a state must be held without power consumption.\cite{wuttig2007phase,abdollahramezani2022reconfigurable} The same properties, however, work against a switchable transmissive display in the visible spectrum. First, the crystalline state of the common chalcogenide PCMs is strongly absorbing at short wavelengths, so it cannot serve as a low-loss transmissive state and the optical efficiency drops after switching.\cite{zhang2019broadband} Second, both switching directions require precisely controlled thermal pulses, crystallization at roughly 150 to 250$\,^{\circ}$C and amorphization by melt-quenching above the melting point (e.g., above 600$\,^{\circ}$C for GST),\cite{abdollahramezani2022electrically,hemmatyar2021enhanced} which calls for pulsed drivers with carefully shaped currents and subjects the material to repeated melt-quench cycles. Vanadium dioxide (VO$_2$), a volatile PCM, avoids both constraints. It undergoes a reversible insulator-to-metal transition (IMT) at a low temperature near 68$\,^{\circ}$C that is accompanied by a pronounced change in both the real and imaginary parts of its refractive index.\cite{morin1959oxides,barker1966infrared} Because the semiconducting phase is the thermodynamic ground state at room temperature, a VO$_2$ device returns passively to that phase once the stimulus is removed, with no reset pulse required.\cite{rensberg2016active} For a switchable display we exploit this by designing the metasurface such that the ground state is the dark state: no power is spent keeping the display dark, the on-state is reached by modest continuous Joule heating to just above 68$\,^{\circ}$C under a direct-current (DC) bias, and the pattern is erased simply by removing the bias. The low transition temperature, the dark ground state, and the simplicity of DC actuation, rather than switching speed, are therefore the reasons for choosing VO$_2$ in this work.

VO$_2$ has accordingly been used in a range of tunable metasurfaces, including amplitude modulators,\cite{kepic2021optically,tripathi2021tunable} Si--VO$_2$ hybrid meta-atoms,\cite{kang2022mid} and nonlocal metasurfaces for analog image processing.\cite{cotrufo2024reconfigurable} A particularly powerful route is to embed VO$_2$ in a Huygens metasurface, which exploits the spectral overlap of electric dipole (ED) and magnetic dipole (MD) Mie resonances to achieve high broadband transmittance with full $2\pi$ phase coverage;\cite{decker2015high} Si--VO$_2$ Huygens metasurfaces have enabled optical limiting and continuously tunable modulation in the near infrared\cite{howes2020optical,oguntoye2023continuously} and electrically tunable switching in the mid-wave infrared.\cite{king2024electrically}

Despite impressive progress, two gaps remain. First, the majority of demonstrated VO$_2$ metasurfaces operate at short- and mid-infrared wavelengths, where the optical contrast of the IMT is largest. Pushing this functionality into the visible spectrum is considerably harder: the index contrast of VO$_2$ shrinks at shorter wavelengths (Supplementary Fig.~1), and the larger extinction coefficient of metallic-phase VO$_2$ makes high transmittance difficult to achieve.\cite{howes2020optical} Second, most demonstrations rely on thermal or optical phase-change excitation rather than direct electrical actuation, which limits integration with electronic control circuitry.\cite{jiang2021electrically} To our knowledge, no prior work has demonstrated a VO$_2$ metasurface operating as a transmissive visible-wavelength display with on-chip electrical drive.

Here we address both gaps with an electrically reconfigurable Si--VO$_2$ Huygens metasurface that operates as a switchable transmissive display at 720~nm wavelength (Fig.~\ref{fig:design}). Throughout this paper, reconfigurable and switchable functionality refer to electrically switching a lithographically defined pattern between a dark state and a transmissive state; the pattern itself is fixed, and the extension to pixel-addressable patterns is discussed later. The device (Fig.~\ref{fig:design}a,~b) consists of cylindrical silicon (Si)--VO$_2$ nanopillars of diameter $D$ on a transparent indium tin oxide (ITO) heater film, and its design combines three elements. First, the metasurface is heterogeneous: two classes of meta-atoms, distinguished by their aspect ratio $h_{\mathrm{Si}}/r$, where $h_{\mathrm{Si}}$ is the height of the Si pillar and $r = D/2$ is its radius (Fig.~\ref{fig:design}a), are spatially arranged to encode a target display pattern. One class of meta-atoms is arranged to show a large transmission on/off ratio between the semiconducting and metallic phases of VO$_2$ (the image meta-atoms), while the remaining meta-atoms transmit identically in both phases (the background meta-atoms). Second, the device works in a reverse-contrast configuration: the transmissive (on) state is the metallic phase of VO$_2$, not the semiconducting phase. The display is therefore normally off at zero applied power, and the image appears only under electrical actuation. Power is consumed only while the image is displayed, which is more favorable than normally-on technologies for the on-demand content typical of monochrome displays (e.g., indicators and markers). Third, the pattern is encoded in the meta-atom geometry rather than in the local phase of the active material. The entire film is therefore switched by a single, unpatterned ITO heater under a continuous 7.4~V DC bias applied through gold contact pads. This removes the per-pixel heaters or laser-writing steps, and the precisely shaped write and erase pulses required when the pattern is written into the local crystalline state of a non-volatile PCM.\cite{hemmatyar2021enhanced,choi2021hybrid} Unlike previous VO$_2$ metasurfaces that switch uniformly,\cite{tripathi2021tunable,kang2022mid,cotrufo2024reconfigurable} the designed metasurface produces a spatially patterned image from a uniform stimulus. The combination of a dark ground state, a single DC-driven heater, and a low transition temperature is what makes the platform simple and energy-efficient.

We validate the design with full-wave electromagnetic simulations and with measurements on fabricated devices. Under electrical bias, the desired image switches cleanly from a dark off-state to a bright on-state with deep-red color (720~nm wavelength), realizing transmissive, electrically driven VO$_2$ metasurface display operation in the visible spectrum.

\section{Results}

\subsection{Device architecture and design principle}
\begin{figure}[htbp]
\centering
\includegraphics[width=0.95\textwidth]{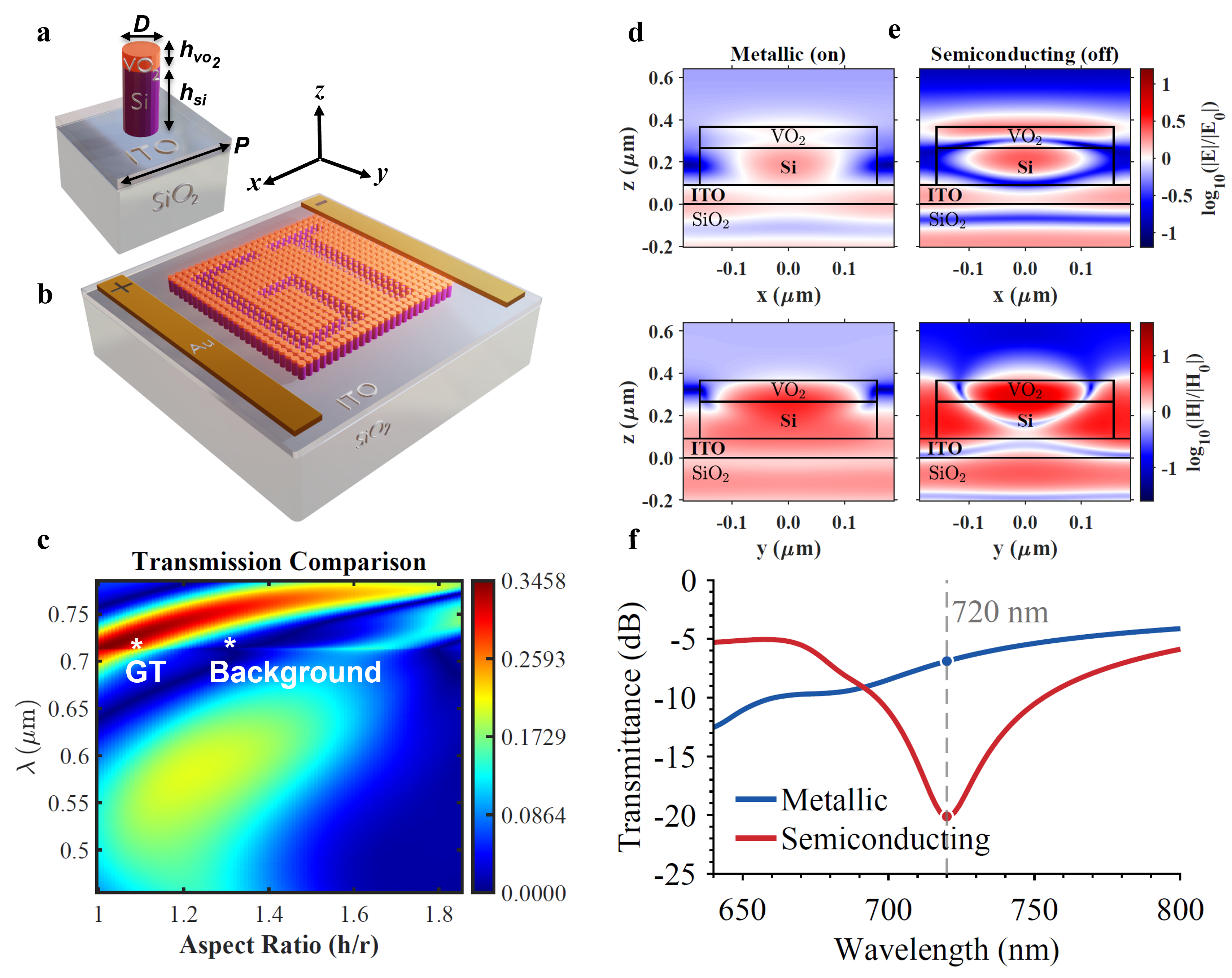}
\caption{\textbf{Device architecture and electromagnetic design of the heterogeneous Si--VO$_2$ metasurface.}
\textbf{a}~Unit cell: a cylindrical VO$_2$ cap (thickness $h_{\mathrm{VO_2}} = 100$~nm) on a Si nanopillar (thickness $h_{\mathrm{Si}} = 175$~nm), both of diameter $D$, on a 90~nm-thick ITO film on a silicon dioxide (SiO$_2$) substrate, arranged in a square lattice with period $P = 375$~nm.
\textbf{b}~Full device: the Georgia Tech (GT) logo is encoded by the two meta-atom classes on the ITO heater film, which is contacted at both ends by gold (Au) pads for electrical biasing.
\textbf{c}~Simulated difference between the transmittances of the structure with VO$_2$ in the metallic and semiconducting phases, $T_{\mathrm{met}} - T_{\mathrm{semi}}$, as a function of the aspect ratio $h_{\mathrm{Si}}/r$ ($r = D/2$) of the Si pillar and the wavelength $\lambda$, for a single unit cell with periodic boundary conditions. Each transmittance is the total transmitted power divided by the incident power. Asterisks mark the image (GT) meta-atom ($h_{\mathrm{Si}}/r \approx 1.1$) and the background meta-atom ($h_{\mathrm{Si}}/r \approx 1.3$).
\textbf{d,~e}~Simulated field distributions through the center of the image meta-atom at $\lambda = 720$~nm for VO$_2$ in the metallic (\textbf{d}, on) and semiconducting (\textbf{e}, off) phases. Top row: $\log_{10}(|E|/|E_0|)$ in the $xz$ plane; bottom row: $\log_{10}(|H|/|H_0|)$ in the $yz$ plane, where $E_0$ and $H_0$ are the incident amplitudes of the electric and magnetic fields, respectively. White, red, and blue mark the incident level, enhancement, and suppression, respectively. Light is incident from the SiO$_2$ side; black lines outline the SiO$_2$, ITO, Si, and VO$_2$ regions.
\textbf{f}~Simulated transmittance spectra of the image meta-atom in the metallic (blue) and semiconducting (red) phases. The dashed line marks $\lambda = 720$~nm, where the transmittance is $-6.9$~dB in the metallic phase and $-20.1$~dB in the semiconducting phase.}
\label{fig:design}
\end{figure}

The device architecture is illustrated in Fig.~\ref{fig:design}a. The unit cell comprises a cylindrical VO$_2$ cap of thickness $h_{\mathrm{VO_2}}$ $= 100$~nm sitting atop a Si nanopillar of thickness $h_{\mathrm{Si}}$ $= 175$~nm, both of diameter $D = 2r$, supported on a 90~nm-thick ITO film on a silicon dioxide (SiO$_2$) substrate. The pillars are arranged in a square lattice with period $P = 375$~nm, which is subwavelength at the operating wavelength in both air and the substrate, so only the zeroth diffraction order propagates. The circular cross-section of the meta-atoms together with the square lattice gives the unit cell four-fold rotational symmetry, so its normal-incidence transmission is polarization-independent, and the device operates identically for any input polarization. Figure~\ref{fig:design}b shows the complete device, in which the areas corresponding to the desired image (a Georgia Tech (GT) logo in this work) are contacted by gold pads at both ends of the ITO film. The ITO layer serves as a transparent resistive heater for electrically triggering the VO$_2$ phase transition via Joule heating, following the on-chip heater integration strategy previously demonstrated for PCM meta-displays.\cite{hemmatyar2021enhanced} DC voltage is applied through lithographically patterned gold contact pads connected to the ITO film, and a bias of 7.4~V is sufficient to heat the VO$_2$ above its transition temperature of $\sim$68$\,^{\circ}$C.

Proper device operation requires careful mode engineering, and the design here is deliberately reversed with respect to a conventional Huygens metasurface. A high-index dielectric nanodisk supports ED and MD Mie resonances. Their spectral positions are set by the diameter and height of the nanodisk.\cite{kuznetsov2016optically,staude2013tailoring,koshelev2021dielectric} Depending on the relative spectral positions of these two resonances, the nanodisk operates in one of two regimes at a given wavelength. In the transmissive regime, the ED and MD resonances overlap spectrally (the Kerker condition). Each nanodisk then scatters light almost entirely in the forward direction, and the array transmits with near-unity efficiency. This is the operating principle of Huygens metasurfaces.\cite{decker2015high,zhao2016dielectric,kerker1983electromagnetic} In the reflective regime, only one of the two resonances is excited at the operating wavelength, or the two resonances are spectrally separated. Each subwavelength nanodisk then scatters light symmetrically forward and backward, and an array of such nanodisks acts as a resonant dielectric mirror at the operating wavelength.\cite{staude2013tailoring,moitra2015large} The aspect ratio of the meta-atom selects between these two regimes at the operating wavelength. Figure~\ref{fig:design}c maps the simulated difference between the metallic- and semiconducting-phase transmittances, $T_{\mathrm{met}} - T_{\mathrm{semi}}$, as a function of aspect ratio and wavelength. We use the reflective regime for the dark state. The aspect ratio of the image meta-atom is chosen such that, with VO$_2$ in its semiconducting (ground) phase, a Mie resonance of the composite Si--VO$_2$ pillar falls at $\lambda = 720$~nm and reflects the incident light. The phase transition of the VO$_2$ cap removes this resonance and opens the transmissive state. The key to encoding a binary display pattern lies in selecting two distinct aspect ratios $h_{\mathrm{Si}}/r$ for the meta-atoms in Fig.~\ref{fig:design}a: (i) for the image (GT) meta-atoms, an aspect ratio of $\sim$1.1 places the semiconducting-phase resonance at the operating wavelength, where $T_{\mathrm{met}} - T_{\mathrm{semi}}$ is maximal; (ii) for the background meta-atoms, an aspect ratio of $\sim$1.3 results in $T_{\mathrm{met}} - T_{\mathrm{semi}} \approx 0$.

Figures~\ref{fig:design}d and \ref{fig:design}e show the simulated electric- and magnetic-field distributions of the image meta-atom at $\lambda = 720$~nm in the two phases, with light incident from the SiO$_2$ side. The field amplitudes are normalized to the corresponding incident field amplitudes and plotted on a logarithmic scale, so that white, red, and blue colors show the incident level, local enhancement, and suppression of the incident field, respectively. In the semiconducting phase (Fig.~\ref{fig:design}e), VO$_2$ is a high-index dielectric with moderate loss (Supplementary Fig.~1), and the composite pillar behaves as a single high-index resonator. The electric field, polarized along $x$ in Fig.~\ref{fig:design}, is enhanced about twofold in the Si core and extends into the VO$_2$ cap. The magnetic field builds up to its maximum in the VO$_2$ cap and the upper part of the Si and wraps around the pillar. This is the field distribution of a dipolar Mie mode in which the cap lies inside the near-field core of the resonator rather than at its periphery. The field above the pillar is suppressed by about an order of magnitude. The pronounced standing wave in the SiO$_2$ substrate shows that the incident light is predominantly reflected, with the remainder dissipated in the lossy cap. The resulting transmittance is $-20.1$~dB (Fig.~\ref{fig:design}f). In the metallic phase (Fig.~\ref{fig:design}d), the real part of the VO$_2$ permittivity drops to less than half of its semiconducting value, and its imaginary part nearly doubles (Supplementary Fig.~1). The first change reduces the optical size of the composite resonator and shifts its resonance away from $\lambda = 720$~nm. The second change lowers the quality factor of the resonance. Both effects are visible in the field maps: the enhancement in the Si core is weaker; the magnetic field no longer localizes in the cap; the standing wave in the substrate nearly disappears; and the field above the pillar recovers to the incident level. The resulting transmittance is $-6.9$~dB. The efficiency of this switching follows from cavity perturbation theory, in which the shift and broadening of a resonance scale with the overlap of its electric field with the region whose permittivity changes,\cite{joannopoulos2008photonic} as in other PCM-loaded resonators.\cite{abdollahramezani2022electrically,abdollahramezani2020tunable,abdollahramezani2021dynamic} Because the cap occupies the region where the mode energy is concentrated, rather than acting as a thin perturbing layer, the moderate index change of VO$_2$ at visible wavelengths is sufficient to switch the resonance off, even though this change is far smaller than in the infrared.\cite{tripathi2021tunable}

This reverse design is what makes the display energy-efficient. The dark state is set by the resonance of the unpowered, semiconducting VO$_2$, so the entire display, including the background and every unlit region of the image, remains dark at zero power. Power is consumed only while the image is displayed, i.e., while the ITO heater holds the VO$_2$ in its metallic phase. In the present device, a single blanket ITO heater switches the entire metasurface, and the image is defined by the meta-atom geometry rather than by which regions are heated. In a future extension of this work, segmenting the heater into individually addressable pixels, discussed below, would further restrict the heated area to the lit pixels.

Figure~\ref{fig:design}f quantifies this contrast for the image meta-atom. At $\lambda = 720$~nm, its transmittance is $-6.9$~dB ($\sim$20\%) in the metallic phase and $-20.1$~dB ($\sim$1\%) in the semiconducting phase, an on/off ratio of 13.2~dB.

\subsection{Device fabrication, characterization and switchable display demonstration}

\begin{figure}[htbp]
\centering
\includegraphics[width=\textwidth]{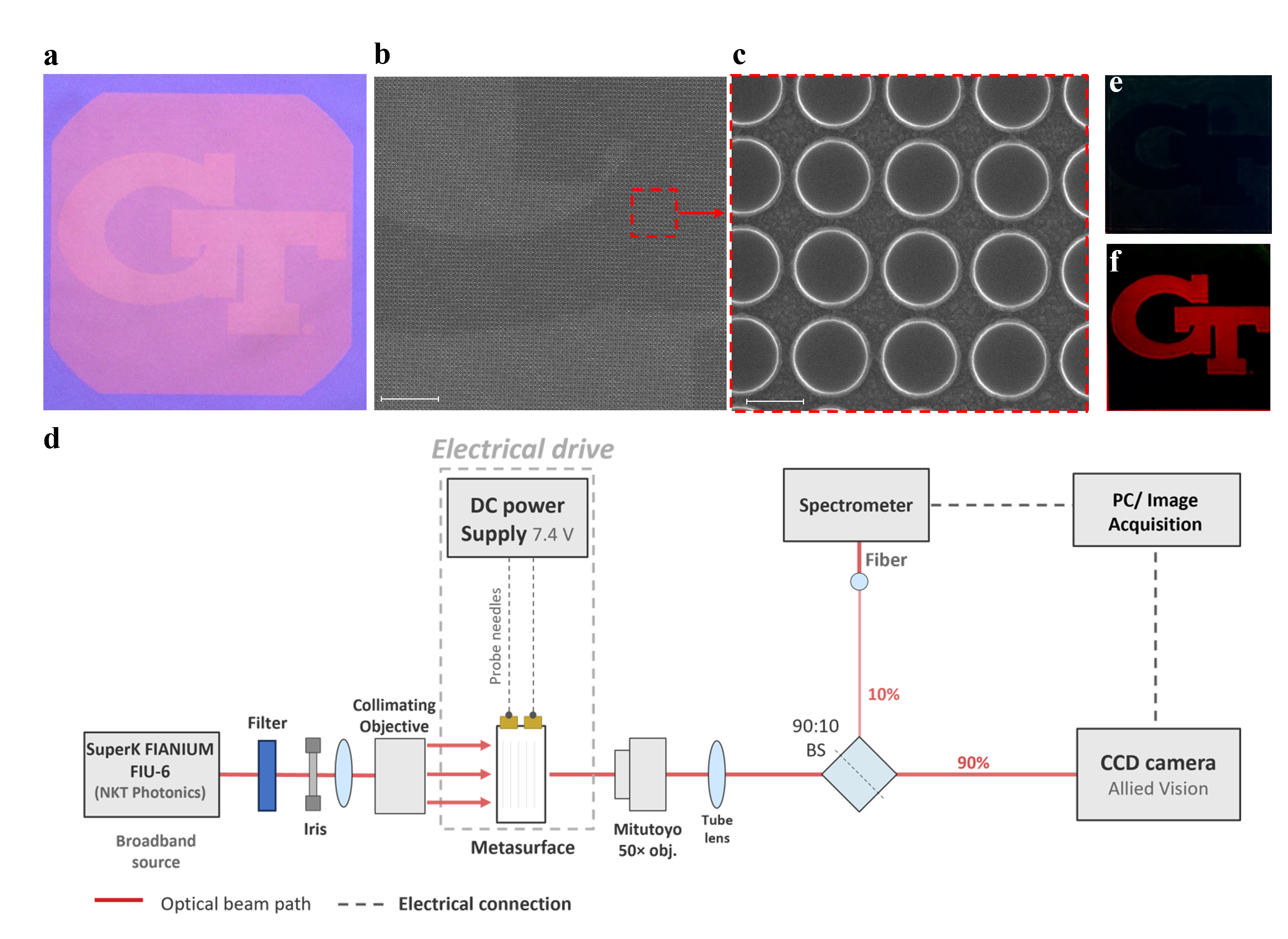}
\caption{\textbf{Fabrication, optical setup, and switchable display demonstration of the Si--VO$_2$ metasurface.}
\textbf{a}~Optical micrograph of the fabricated device. The GT lettering is formed by meta-atoms whose aspect ratio differs from that of the surrounding background meta-atoms.
\textbf{b}~Scanning electron microscopy (SEM) image of the nanopillar array in the image (GT) region.
\textbf{c}~Magnified SEM view of the region marked by the red dashed box in \textbf{b}. Scale bars: 2~$\mu$m (\textbf{b}) and 500~nm (\textbf{c}).
\textbf{d}~Schematic of the optical characterization setup. Light from a supercontinuum source is filtered to a 10~nm band (full width at half maximum) centered at $\lambda = 720$~nm, collimated, and transmitted through the metasurface. The transmitted image is collected by a 50$\times$ objective and a tube lens and is split 90:10 between a charge-coupled-device (CCD) camera and a fiber-coupled spectrometer. A direct-current (DC) power supply biases the device at 7.4~V through probe needles on the Au contact pads.
\textbf{e}~Transmission micrograph of the device at $\lambda = 720$~nm in the off-state (semiconducting phase, no applied voltage).
\textbf{f}~Transmission micrograph of the device at $\lambda = 720$~nm in the on-state (metallic phase, 7.4~V DC bias).}
\label{fig:experiment}
\end{figure}

The ITO, Si, and VO$_2$ layers were deposited and patterned into the two-diameter nanopillar array by electron-beam lithography (EBL) and reactive-ion etching, with chromium/gold (Cr/Au) contacts to the ITO heater (Methods). The optical micrograph of the fabricated metaphotonic device is shown in Fig.~\ref{fig:experiment}a, the lettering defined by regions of distinct pillar geometry. Figure~\ref{fig:experiment}b presents a high-magnification scanning electron microscopy (SEM) image of the nanopillar array, revealing well-defined cylindrical pillars arranged on a periodic square lattice. A zoomed view of a selected region (Fig.~\ref{fig:experiment}c) further confirms uniform pillar diameters and inter-pillar spacing consistent with the designed period of 375~nm.

For optical testing (Fig.~\ref{fig:experiment}d), a supercontinuum source, spectrally filtered to a narrow band (10~nm full width at half maximum, FWHM) centered at $\lambda = 720$~nm, illuminates the metasurface at normal incidence, and the transmitted light is imaged onto a charge-coupled-device (CCD) camera with a fiber-coupled spectrometer on a 10\% tap; the device is biased at 7.4~V through probe needles (Methods).

The switchable display operation is shown in Figs.~\ref{fig:experiment}e and \ref{fig:experiment}f. With no applied voltage, the VO$_2$ is semiconducting, and the entire metasurface is uniformly dark at $\lambda = 720$~nm, consistent with the normally off design (Fig.~\ref{fig:experiment}e). Under a 7.4~V DC bias, the ITO heater drives the VO$_2$ through its IMT; thermal imaging confirms the active region reaches $\sim$69$\,^{\circ}$C while the surrounding substrate stays near room temperature (Supplementary Fig.~4). The image meta-atoms then switch to a bright transmissive state against the background (Fig.~\ref{fig:experiment}f), whose meta-atoms do not change between the two phases. Switching is fully reversible: removing the bias lets the film cool back to the semiconducting phase and restores the dark state. The measured on/off transmitted power contrast ratio of the image is 11~dB, close to the simulated 13.2~dB (Fig.~\ref{fig:design}f); the small reduction reflects fabrication imperfections in the pillar dimensions and the finite measurement dynamic range.

\section{Discussion}

The demonstrated device extends Si--VO$_2$ metasurfaces, developed previously for near- and mid-infrared optical limiting and switching,\cite{howes2020optical,king2024electrically} into the visible spectrum, which is an essential step in developing switchable transmissive displays. The two conventional obstacles to visible light operation, the smaller index contrast of VO$_2$ and its larger metallic-state absorption at short wavelengths, are turned to advantages in our work through the reverse design: the aspect ratio places the meta-atom resonance at $\lambda = 720$~nm in the semiconducting phase, where the resonant pillar reflects the incident light, while in the metallic phase the lower index and higher loss of VO$_2$ shift and damp this resonance and open the transmissive state instead of penalizing it.

The image is encoded geometrically. Unlike approaches in which the pattern is written into the local crystalline state of a non-volatile PCM,\cite{choi2021hybrid} both meta-atom classes here contain identical VO$_2$ caps and differ only in aspect ratio, so the entire film is switched by a single ITO heater, and the spatial pattern is set by the geometry alone; the energy saving comes from the normally off operation, not from partial heating of the device. In the future, a pixelated ITO heater that selectively heats the desired region of the display could both lower the operating power and allow a desired image to be formed. The four-fold rotational symmetry of the cylindrical meta-atoms on a square lattice also makes the response polarization-independent at normal incidence, as also reported for symmetric nonlocal VO$_2$ metasurfaces.\cite{cotrufo2024reconfigurable} This removes the need for an input polarizer, whereas deliberately anisotropic meta-atoms (for example, elliptical pillars) would instead add a polarization degree of freedom for multiplexing.

The normally off architecture is the main practical advantage: the dark state is the zero-power ground state, and the 7.4~V drive suits standard low-voltage electronics. The display is also fail-safe: if the drive is interrupted, the VO$_2$ cools back to its semiconducting phase, and the display returns to the dark state instead of retaining a stale image. Because the IMT is volatile, the on-state must be held by continuous heating, so the energy benefit is largest for sparse (e.g., on-demand) display contents and smaller for persistently bright images, where a non-volatile platform may be preferable.

\textit{Applications and outlook.} Even as demonstrated, the device is a compact, electrically switched monochrome transmissive display operating at a single visible wavelength ($\lambda = 720$~nm), a fixed-pattern format directly useful for switchable indicators, transmissive logos, and optical markers. Its switching time, set by the thermal response of the heater and film rather than by the intrinsic (sub-picosecond) VO$_2$ transition,\cite{hallman2021sub} is millisecond-scale and therefore sufficient for display refresh rates. Reduced thermal mass or active cooling could shorten it further where faster modulation is wanted. The same demonstration points to a fully addressable display: because the two meta-atom classes separate switching from masking, segmenting the ITO into individually addressed heaters would make the image electrically programmable rather than fixed by lithography and would restrict the heated area, and hence the power, to the lit pixels, with the high-contrast (image) meta-atoms tiling the active area, and the unswitched (background) meta-atoms forming fixed borders. The same design approach can also be used to create adjacent pixels that operate at different colors (red, green, and blue) by scaling the meta-atom dimensions, enabling color displays. The blue channel is expected to be the most challenging, because the index contrast of VO$_2$ decreases and its absorption in both phases increases toward shorter wavelengths (Supplementary Fig.~1). The integrated ITO heater already supplies the on-chip electrical interface that addressability requires, unlike externally heated VO$_2$ metasurfaces.\cite{cotrufo2024reconfigurable} The resolution is therefore set mainly by the heater layout and the thermal isolation between pixels. More broadly, an addressable array is a thin, polarization-independent reconfigurable amplitude mask; cycling it through a set of known binary codes would provide the coded measurements used in coded-aperture imaging, where the flat, integrable form factor is the main advantage over bulkier programmable masks, with the thermal switching best suited to static or slowly varying scenes.

In summary, we have designed, fabricated, and experimentally demonstrated an electrically reconfigurable Si--VO$_2$ Huygens metasurface that operates as a switchable transmissive display at the visible wavelength of 720~nm. The electromagnetic mode engineering, enabled by our heterogeneous meta-atom design with two distinct aspect ratios for the image and background meta-atoms, provides high-contrast binary image switching upon the electrically driven IMT of VO$_2$. The normally off architecture, single-heater DC actuation at 7.4~V, low transition temperature, and transmission-mode operation at a visible wavelength address the loss and actuation obstacles that have limited PCM-based displays at short wavelengths, and extend VO$_2$-based metaphotonic devices, so far demonstrated at infrared wavelengths,\cite{howes2020optical,oguntoye2023continuously,king2024electrically} to visible-wavelength display operation. Our results establish a practical pathway toward ultra-thin, flat-form-factor switchable displays, spatial light modulators, and reconfigurable optical elements operating at visible wavelengths.

\section{Methods}

\subsection{Electromagnetic simulations}
Full-wave electromagnetic simulations were performed using the three-dimensional finite-difference time-domain (3D FDTD) method with Ansys Lumerical FDTD (Ansys, Inc., Canonsburg, PA, USA). Each simulation models a single unit cell (one meta-atom) with periodic boundary conditions along $x$ and $y$, which represents an infinite periodic array of identical meta-atoms. The image and background regions are therefore designed from the responses of their constituent meta-atoms. The unit cell is illuminated from the SiO$_2$ side by a normally incident plane wave whose electric field is polarized along $x$ (the $xz$ plane of Fig.~\ref{fig:design}d). Because the circular meta-atoms on a square lattice have four-fold rotational symmetry, the normal-incidence response is independent of the polarization, and the polarization direction is specified here only to define the planes of the field maps in Figs.~\ref{fig:design}d and \ref{fig:design}e. Perfectly matched layers (PMLs) terminate the simulation domain at its top and bottom boundaries along the propagation ($z$) direction, absorbing the transmitted and reflected waves without spurious reflections. The complex optical constants of VO$_2$ (both phases), ITO, Si, and the SiO$_2$ substrate were all obtained from spectroscopic ellipsometry on reference films; the VO$_2$ and ITO data are shown in Supplementary Figs.~1 and~2, respectively. The SiO$_2$ substrate was modeled as a semi-infinite half-space.

\subsection{Device fabrication}
A 90~nm-thick ITO film was first deposited on a SiO$_2$ substrate and patterned by a lift-off process to define the microheater. The ITO was deposited by radio-frequency (RF) sputtering from an indium oxide/tin oxide (In$_2$O$_3$/SnO$_2$; 90/10~wt\%) target in an argon (Ar) plasma (75~W, $\sim$$5\times10^{-3}$~Torr). Because the microheater conductivity directly sets the efficiency of Joule heating, the film was subjected to rapid thermal annealing (RTA) at 500$\,^{\circ}$C for 60~min under a controlled oxygen (O$_2$) flow, which reduced the sheet resistance from 751 to 38~$\Omega$/sq. The improvement is attributed to enhanced crystallinity and tin (Sn)-dopant activation; the oxygen-rich ambient additionally suppresses optical absorption losses, which is essential for integrating the microheater with the photonic layer.

A 175~nm Si layer was then deposited by electron-beam evaporation, chosen to ensure robust adhesion to the underlying ITO microheater. Subsequently, a 100~nm VO$_2$ layer was deposited by RF magnetron sputtering from a vanadium target at a substrate temperature of 650$\,^{\circ}$C in an Ar/O$_2$ atmosphere, with O$_2$ comprising 7\% of the total gas flow. After deposition, the film was annealed in situ under the same temperature and gas conditions to promote the formation and stabilization of the stoichiometric VO$_2$ (V$^{4+}$) phase.

The metasurface was defined by EBL using hydrogen silsesquioxane (HSQ), a negative-tone electron-beam resist chosen for its high resolution and its ability to serve as a robust etch mask. To pattern features with multiple critical dimensions and high aspect ratios on the relatively rough VO$_2$ surface (Supplementary Fig.~3), a bilayer resist strategy was adopted: a 300~nm polymethyl methacrylate (PMMA) underlayer was deposited beneath the HSQ. The PMMA improved resist adhesion on the rough VO$_2$ surface, provided partial planarization for a smoother lithographic surface, and enabled reliable definition of high-aspect-ratio nanoscale features. It also simplified resist removal: conventional stripping of HSQ often requires buffered oxide etch (BOE), which raises compatibility concerns with oxide-containing structures, whereas the PMMA underlayer allowed the full stack to be lifted off in acetone, avoiding BOE and minimizing damage to the underlying device layers. SurPass~3000 was applied as an adhesion promoter prior to HSQ coating. A $\sim$500~nm HSQ layer was then spin-coated and overcoated with a conductive, water-soluble Espacer film to suppress charging during EBL (exposure fields of $500 \times 500~\mu$m$^2$). After exposure, the Espacer was removed in deionized (DI) water, the HSQ was developed in 25\% tetramethylammonium hydroxide (TMAH) and rinsed in DI water, and the pattern was transferred into the PMMA underlayer by oxygen plasma.

The pattern was subsequently transferred into the VO$_2$ layer by inductively coupled plasma reactive-ion etching (ICP-RIE) using an argon/chlorine (Ar (75\%)/Cl$_2$ (25\%)) gas mixture, and into the underlying Si layer by a chlorine (Cl$_2$)-based ICP-RIE process. The etching conditions were optimized to achieve anisotropic etching with vertical sidewalls while preserving the designed feature dimensions, yielding vertical, high-aspect-ratio etch profiles (trench aspect ratios exceeding 6:1) with good dimensional fidelity across the device. Finally, chromium/gold (Cr/Au) contact pads were deposited at both ends of the ITO microheater (a thin Cr adhesion layer followed by Au deposition) to provide low-resistance contacts for current injection and Joule heating. This flow enables monolithic integration of a transparent microheater, phase-change VO$_2$, and a high-aspect-ratio dielectric metasurface on a single substrate, providing a scalable route toward dynamically tunable metaphotonic devices.

\subsection{Optical characterization}
Broadband illumination was provided by a SuperK FIANIUM FIU-6 supercontinuum source (NKT Photonics), spectrally filtered by a SuperK SELECT acousto-optic tunable filter (NKT Photonics; tunable over 400--800~nm) to a narrow band centered at $\lambda = 720$~nm with a full width at half maximum (FWHM) of 10~nm. The filtered light was collimated through an iris and a collimating objective to produce a uniform plane-wave illumination on the metasurface. The transmitted image was collected by a Mitutoyo 50$\times$ long-working-distance infinity-corrected objective lens and focused by a tube lens onto a 90:10 beam splitter. The 90\% arm directed the image to an Allied Vision CCD camera for real-space imaging at $\lambda = 720$~nm. The 10\% arm was fiber-coupled to a spectrometer that was used to verify the center wavelength and bandwidth of the illumination. For the display switching demonstration, the device was electrically biased using a DC power supply connected to the gold contact pads via probe needles.

\subsection{Material characterization}
The complex optical constants of VO$_2$ (both phases) and ITO were measured by variable-angle spectroscopic ellipsometry using a J.A. Woollam ellipsometer over the $\sim$370--1600~nm wavelength range; the VO$_2$ film was measured at room temperature and at 80$\,^{\circ}$C to access the semiconducting and metallic phases, respectively (Supplementary Figs.~1 and~2). The temperature distribution of the operating device under DC bias was imaged with an infrared thermal camera (Supplementary Fig.~4).

The surface morphology of the VO$_2$ film was characterized by atomic force microscopy (AFM). The film exhibited root-mean-square (RMS) roughness ($R_q$) values of 5.20 and 4.81~nm, with corresponding average roughness ($R_a$) values of 4.12 and 3.74~nm; the similar values across the scanned areas indicate reasonably uniform morphology (Supplementary Fig.~3). This roughness complicates subsequent nanofabrication: height variations cause non-uniform resist coverage during spin coating, which degrades EBL exposure uniformity and pattern-transfer accuracy and can limit the resolution of nanoscale features. To mitigate these effects, the bilayer (PMMA/HSQ) resist stack described above was used to improve pattern transfer and process robustness on the rough VO$_2$ surface.

\section*{Data availability}
The data supporting the findings of this study are available from the corresponding author upon reasonable request.

\section*{Acknowledgements}
This research was developed with funding from the Defense Advanced Research Projects Agency (DARPA)
under grant number FA8650-22-C-7207 (Coded Visibility). The views, opinions and/or findings expressed
are those of the authors and should not be interpreted as representing the official views or policies of the
Department of Defense or the U.S. Government. The authors gratefully acknowledge support from the
Georgia Institute of Technology's Institute for Matter and Systems (IMS). This work was performed in part at the Georgia Tech Institute for Matter and Systems, a member of the National Nanotechnology Coordinated Infrastructure (NNCI), which is supported by the National Science Foundation. Distribution Statement A: Approved for Public Release, Distribution Unlimited.

\section*{Author contributions}
The main idea of using VO$_2$-based switchable display was developed by M.R.M. and A.A. The simulations and inverse design were performed by M.R.M. H.A. performed all the material characterization work. H.A. developed and optimized the fabrication process with contributions from A.Z. and D.B. M.R.M. and S.J. developed the characterization setup. M.R.M. and H.A. performed the device characterization. A.A. led and supervised the project. All authors contributed to the writing and review of the paper.

\section*{Competing interests}
The authors declare no competing interests.

\bibliography{achemso-demo}

\end{document}


\begin{abstract}
This document contains supplementary figures for the main text: the measured optical constants of VO$_2$ and ITO (Supplementary Figures~S1 and~S2), the AFM surface characterization of the VO$_2$ film (Supplementary Figure~S3), and infrared thermal-camera imaging of the device under electrical bias (Supplementary Figure~S4).
\end{abstract}

\renewcommand{\thefigure}{S\arabic{figure}}
\renewcommand{\thetable}{S\arabic{table}}
\setcounter{figure}{0}
\setcounter{table}{0}
\newpage
\section*{Supplementary Figures}

\begin{figure}[htbp]
\centering
\includegraphics[width=0.95\textwidth]{figs/VO2_optical_properties.png}
\caption{\textbf{Measured optical constants of the VO$_2$ thin film.}
\textbf{(a)}~Refractive index $n$ and \textbf{(b)}~extinction coefficient $k$ of VO$_2$ in the metallic (blue) and semiconducting (red) phases, obtained by variable-angle spectroscopic ellipsometry. The dashed line marks the 720~nm operating wavelength. At 720~nm the semiconducting phase has $n \approx$ 3.30 and $k \approx$ 0.26, while the metallic phase has $n \approx$ 2.20 and $k \approx$ 0.78. The contrast in both $n$ and $k$ diminishes toward shorter wavelengths, which underlies the difficulty of operating VO$_2$ metasurfaces in the visible spectrum relative to the infrared.}
\label{fig:vo2_optical}
\end{figure}

\begin{figure}[htbp]
\centering
\includegraphics[width=0.95\textwidth]{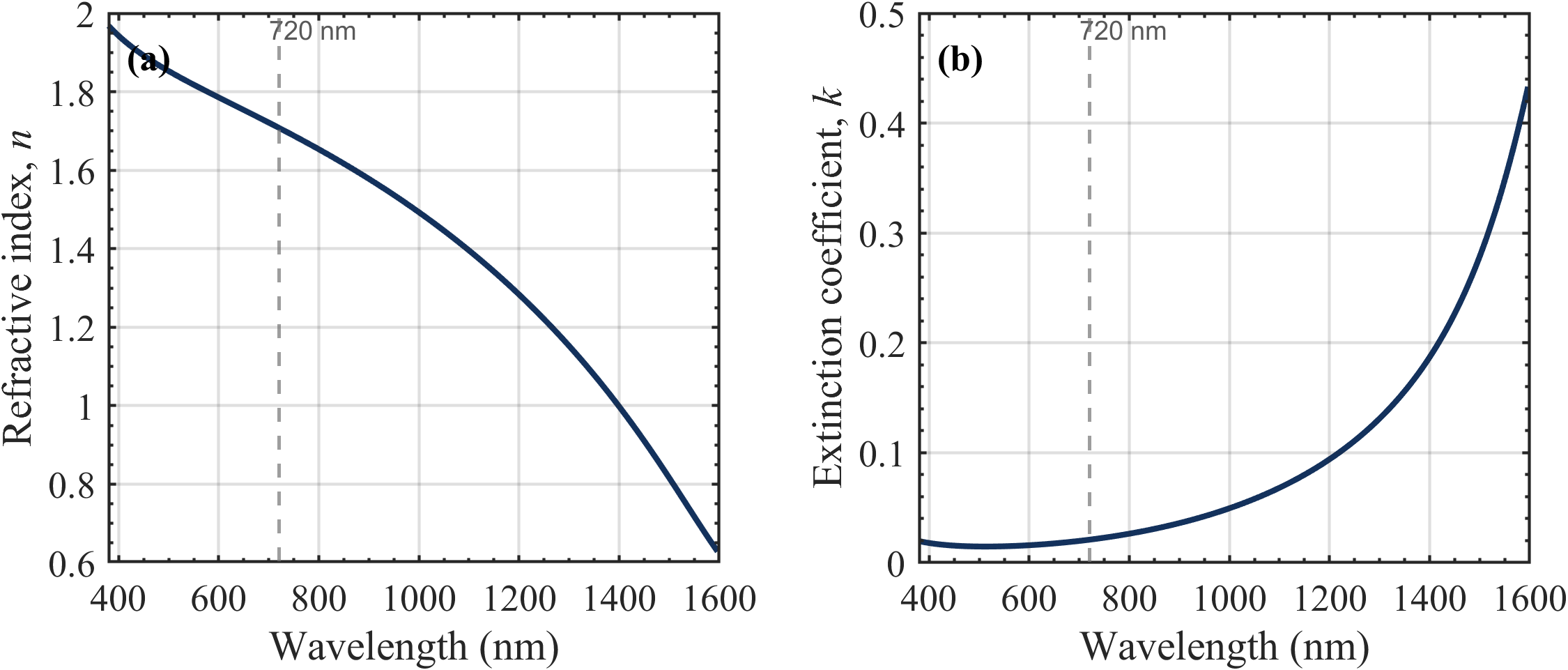}
\caption{\textbf{Measured optical constants of the ITO film.}
\textbf{(a)}~Refractive index $n$ and \textbf{(b)}~extinction coefficient $k$ of the sputtered, rapid-thermal-annealed ITO film, obtained by spectroscopic ellipsometry. The dashed line marks the 720~nm operating wavelength, where $n \approx$ 1.70 and $k \approx$ 0.02, confirming low-loss transparency in the visible. The rising extinction toward the near infrared is consistent with free-carrier (Drude) absorption in the conductive film.}
\label{fig:ito_optical}
\end{figure}

\begin{figure}[htbp]
\centering
\includegraphics[width=0.9\textwidth]{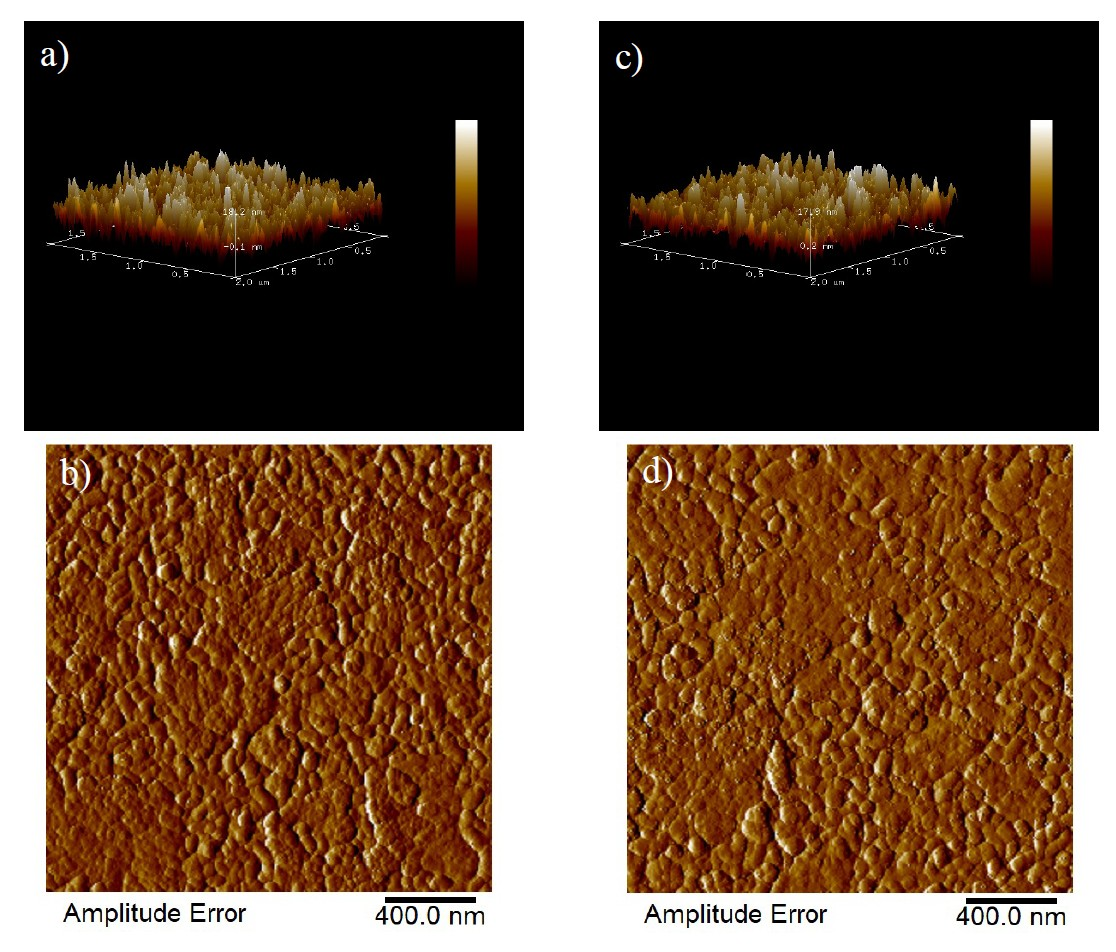}
\caption{\textbf{AFM characterization of the VO$_2$ surface.}
AFM of a 100~nm VO$_2$ film deposited on a silicon substrate. \textbf{(a,c)}~Three-dimensional surface topography and \textbf{(b,d)}~the corresponding $2 \times 2~\mu$m$^2$ height maps for two representative regions. The surface exhibits an RMS roughness ($R_q$) of approximately 5~nm, an average roughness ($R_a$) of approximately 4~nm. This roughness motivates the bilayer (PMMA/HSQ) resist process described in Methods.}
\label{fig:afm}
\end{figure}

\begin{figure}[htbp]
\centering
\includegraphics[width=0.95\textwidth]{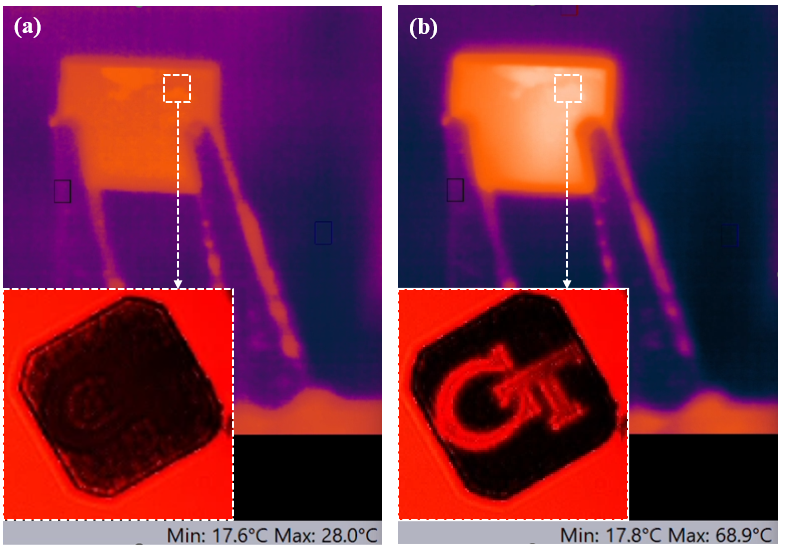}

\caption{\textbf{Thermal imaging of the device under electrical bias.}
Infrared thermal-camera images of the Si--VO$_2$ metasurface chip in the off (a) and on (b) states. The dashed white box marks the GT logo region, and the insets show optical micrographs of this region at $\lambda = 720$~nm in the corresponding states.
\textbf{(a)}~Below the switching threshold, the heated area reaches a maximum of 28.0$\,^{\circ}$C, well below the insulator-to-metal transition of VO$_2$ (about 68$\,^{\circ}$C). The VO$_2$ remains semiconducting, and the logo stays dark (inset).
\textbf{(b)}~Under a 7.4~V DC bias, Joule heating in the ITO film raises the maximum temperature of the metasurface region to 68.9$\,^{\circ}$C, at the transition temperature of VO$_2$, and the logo switches to its bright transmissive state (inset).
In both states the heating is confined to the ITO-covered area between the Au contacts, which is heated uniformly, consistent with a single global heater; the surrounding substrate stays near ambient (minimum 17.6$\,^{\circ}$C in (a) and 17.8$\,^{\circ}$C in (b)).}

\label{fig:thermal}
\end{figure}
\clearpage
\section*{Distribution statement}
Distribution Statement A: Approved for Public Release, Distribution Unlimited.
